\documentclass[a4paper]{jpconf}
\usepackage{hyperref}
\usepackage{float}
\hypersetup{colorlinks,linkcolor=red,citecolor=cyan} 
\usepackage{graphicx}
\usepackage{slashed}
\begin{document}
%\allowdisplaybreaks
%\setcounter{equation}{0}

%December 7  2026
% May 15  2026

\title{The not so simple simple harmonic oscillator and the not so square square well}
\author{Philip D. Mannheim}
\address{Department of Physics, University of Connecticut, Storrs, CT 06269, USA}
 \ead{philip.mannheim@uconn.edu }

\begin{abstract}
We present some new solutions to the simple harmonic oscillator and square well potentials. We show that the simple harmonic oscillator has four independent, non-overlapping, inequivalent representations of the oscillator commutation relations, based on vacua annihilated by $a$, $a^{\dagger}a$, $a^{\dagger}$ or $aa^{\dagger}$. We find solutions that grow linearly in time, to thus not be energy eigenstates. In these solutions the Hamiltonian is neither Hermitian nor diagonalizable, but instead possesses an antilinear PT symmetry (P denotes parity, T denotes time reversal). Despite the linear in time growth, we show that probability is still conserved. For the finite depth square well we show that  because of  $PT$ symmetry  there are two complex energy plane poles in the scattering amplitude, not one, with the two poles nonetheless leading to just one observable resonance. One of the poles leads to time delay and is associated with the production of an unstable state, while the other pole leads to an equal and opposite time advance  (viz. negative time delay) associated with the decay product that the unstable state decays into. In analog, there is no net time delay in the decay of excited atomic states, with their decay being instantaneous. Just such an effect has recently been observed experimentally.  Our study shows that antilinear symmetry is richer than Hermiticity, and broadens the reach of quantum theory.

\noindent
\textbf{simple: 
easily understood or done; presenting no difficulty}

\noindent
\textbf{square: conventional; old-fashioned}
\end{abstract}

\medskip
\section{THE VARIOUS EXACT SOLUTIONS OF INTEREST}
\label{S1}
\medskip
In this paper we present some non-standard quantum-mechanical results for the simple harmonic oscillator and the square well as part of our general study \cite{Mannheim1,Mannheim2, Mannheim3} of these two systems where many of these results can be found. (The square well is discussed in \cite{Mannheim1} and \cite{Mannheim3}, and the harmonic oscillator is discussed  in \cite{Mannheim2}). To orient the reader we first illustrate the issues involved by studying the free system.

\medskip
\subsection{The free system}
\medskip

The free one-dimensional Schr\"odinger equation 
$$i\hbar \frac{\partial \psi(x,t)}{\partial t}=-\frac{\hbar^2}{2m}\left(\frac{\partial}{\partial x}\right)^2\psi(x,t)$$ has energies of the form $$E=\frac{\hbar^2k^2}{2m}.$$ They are twofold degenerate with eigenfunctions 
$$\psi(k)=e^{ikx},\qquad \psi(-k)=e^{-ikx}.$$ 
However for $E=0$, $k=0$  the two solutions collapse onto just one  solution, viz. $\psi(0)=1$. The solution that is lost  is replaced by  the $k\rightarrow 0$ limit $$\frac{[e^{ikx}-e^{-ikx}]}{2ik}\rightarrow x.$$ 
Since $i\hbar\partial_tx=0$, $-(\hbar^2/2m)x^{\prime\prime}=0$ (the prime denotes $\partial_x$), this solution  satisfies the Schr\"odinger equation with energy eigenvalue $E=0$. 

This solution is accompanied by yet another  solution, one not an energy eigenstate at all. To find it we set $\psi(x,t)=f(x)t+ig(x)$, and obtain
$$i\hbar f(x)=-(\hbar^2/2m)[f^{\prime\prime}(x)+ig^{\prime\prime}(x)],$$
with solution
$$f^{\prime\prime}(x)=0,\qquad g^{\prime\prime}(x)=-(2m/\hbar)f(x), \qquad \psi(x,t)=tx-\frac{imx^3}{3\hbar},$$ 
to thus not be stationary but to instead grow linearly in time.
Thus for special values of the energy we find an accompanying  linear in time behavior. We shall see that this $ft+ig$ type structure is quite general, and that despite its appearance it can still lead to probability conservation.

As well as real energy solutions the free theory also has complex ones. If we set $E=E_R+iE_I$, $k=k_R+ik_I$, then $E_R=(\hbar^2/2m)(k_R^2-k_I^2)$ and $E_I=(\hbar/m)k_Rk_I$. On taking $E_R$ and $k_R$ to both be positive (i.e., above the $E=0$ threshold and outgoing), we see that $E_I$ and $k_I$ both have the same sign, i.e., both positive or both negative. With the wave function being 
$$\psi(x,t)=e^{ik_Rx-k_Ix-iE_Rt+E_It},$$
 we recognize two solutions: $\psi_+(E_I>0,k_I>0)$ and $\psi_-(E_I<0,k_I<0)$, with $\psi_+(E_I>0,k_I>0)$ growing exponentially in time while falling exponentially in space, and $\psi_-(E_I<0,k_I<0)$ growing exponentially in space while falling exponentially in time. Their  
 \begin{eqnarray}
 \psi^*_+(E_I>0,k_I>0)\psi_-(E_I<0,k_I<0)=1,\quad \psi^*_-(E_I<0,k_I<0)\psi_+(E_I>0,k_I>0)=1
 \label{1.1a}
 \end{eqnarray}
 overlaps are  well behaved, neither growing nor falling in space or time, and having the same normalization as standard plane waves that have real energy and momentum, to thus be just as acceptable physically. However, their overlaps with themselves:  
  \begin{eqnarray}
 &\psi^*_+(E_I>0,k_I>0)\psi_+(E_I>0,k_I>0)=e^{2E_It-2k_Ix},
 \nonumber\\
 &\psi^*_-(E_I<0,k_I<0)\psi_-(E_I<0,k_I<0)=e^{2E_It-2k_Ix},
 \label{1,2a}
 \end{eqnarray}
 are not well behaved, with the former growing exponentially in time while the latter grows exponentially in space, and with neither overlap being time independent. While the $\psi_+(E_I>0,k_I>0)$ and $\psi_-(E_I<0,k_I<0)$ solutions are not thought to be of interest for the free theory,  we will meet an analog of them in our discussion below of the finite depth square well where these states can serve as in and out states for the decay of unstable states that the square well potential can produce. And through the use of the pseudo-Hermiticity that this sector possesses we will obtain a realization of the theory (see (\ref{6.3}) below) in which all overlaps are time independent and have no exponential growth in space.

\medskip
\subsection{The simple harmonic oscillator}
 \medskip
 
The standard, non-relativistic, one-dimensional, quantum-mechanical, simple  harmonic oscillator is based on the Hamiltonian 
$$\hat{H}=\frac{\hat{p}^2}{2m}+\frac{1}{2}m\omega^2\hat{q}^2$$ and quantization condition  $$[\hat{q},\hat{p}]=i\hbar.$$ Its wave functions obey the Schr\"odinger equation
\begin{eqnarray}
i\hbar \frac{\partial \psi(q,t)}{\partial t}=\left[ -\frac{\hbar^2}{2m}\left(\frac{\partial}{\partial q}\right)^2+\frac{m\omega^2 q^2}{2}\right]\psi(q,t).
\label{1.1}
\end{eqnarray}
With $\hat{p}=-i\hbar\partial/\partial q$ it has positive energy eigenvalues of the form 
$$E_n=(n+1/2)\hbar \omega,$$  with $n=0,1,2,3,...,$ with eigenfunctions 
$$\psi_n(q,t)=e^{-iE_nt/\hbar}H_n(q)e^{-q^2m\omega/2\hbar},$$ where the $H_n(q)$ are Hermite polynomials. Each of these solutions is normalizable with normalization $$\int_{-\infty}^{\infty}dq \psi^*_n(q,t)\psi_n(q,t)$$ being finite for each $n$.

Since the equation
\begin{eqnarray}
\left[ -\frac{\hbar^2}{2m}\left(\frac{\partial}{\partial q}\right)^2+\frac{m\omega^2 q^2}{2}\right]\psi_n(q,t)=E_n\psi_n(q,t)
\label{1.2}
\end{eqnarray}
is a second-order differential equation in $q$, for any given $E_n$ there must be two, thus degenerate, solutions. To find the second solution for the ground state we set $\bar{\psi}(q,t)=e^{-iE_0t/\hbar}e^{-q^2m\omega/2\hbar}f(q)$. And with the prime denoting the derivative with respect to $q$, we find that $f(q)$ obeys 
\begin{eqnarray}
-\frac{\hbar^2}{2m}\left[f^{\prime\prime}-\frac{2qm\omega}{\hbar}f^{\prime}\right]=0, \qquad e^{q^2m\omega/\hbar}\frac{d}{dq}\left(e^{-q^2m\omega/\hbar}f^{\prime}\right)=0.
\label{1.3}
\end{eqnarray}
Other than the constant solution (viz. the one associated with the standard ground state) we obtain \cite{Mannheim2}
\begin{eqnarray}
f^{\prime}(q)=e^{q^2m\omega/\hbar}, \qquad f(q)=\int_0^q dy e^{y^2m\omega/\hbar}=\left(\frac{\hbar}{m\omega}\right)^{1/2}\int_0^{(m\omega/\hbar)^{1/2}q}dz e^{z^2}.
\label{1.4}
\end{eqnarray}
We recognize $\int_0^{(m\omega/\hbar)^{1/2}q} dz e^{z^2}$ as   the imaginary error function ${\rm erfi}((m\omega/\hbar)^{1/2}q)$ (as multiplied by  an irrelevant  $\pi^{1/2}/2$ normalization factor).

To determine the asymptotic  behavior of the solution we set
\begin{eqnarray}
\frac{f(q)}{e^{q^2m\omega/\hbar}}=\frac{\int_0^q dy e^{y^2m\omega/\hbar}}{e^{q^2m\omega/\hbar}},
\label{1.5}
\end{eqnarray}
and using l'H\^opital's rule (ratio of derivatives for two divergent functions) obtain the asymptotic
\begin{eqnarray}
\frac{f(q)}{e^{q^2m\omega/\hbar}}\rightarrow \frac{e^{q^2m\omega/\hbar}}{2q (m\omega/\hbar)e^{q^2m\omega/\hbar}}= \frac{\hbar}{2qm\omega}.
\label{1.6}
\end{eqnarray}
Thus finally we have
\begin{eqnarray}
f(q)\rightarrow \frac{\hbar}{2qm\omega}e^{q^2m\omega/\hbar}, \qquad e^{-q^2m\omega/2\hbar}f(q)\rightarrow \frac{\hbar}{2qm\omega}e^{q^2m\omega/2\hbar}.
\label{1.7}
\end{eqnarray}
Even though the solution in (\ref{1.7}) diverges at large $q$, it has positive energy $E_0=\hbar\omega/2$, and should not be confused with the eigenfunction $e^{q^2m\omega/2\hbar}$ (viz. no additional $1/q$ factor) that holds for all $q$ and has negative energy $-\hbar\omega/2$. The solution we have in (\ref{1.7}) is strictly a positive energy solution.

To obtain the non-leading terms in our solution we recall the asymptotic power series expansion of ${\rm erfi}(z)$, viz. 
\begin{eqnarray}
f(q)&=&\int_0^q dy e^{y^2m\omega/\hbar}=\left(\frac{\hbar}{m\omega}\right)^{1/2}\int_0^{(m\omega/\hbar)^{1/2}q}dx e^{x^2},
\nonumber\\
\int_0^{z}dy e^{y^2}&=&\frac{e^{z^2}}{2z}\sum_{k=0}^{\infty} \frac{(2k-1)!!}{(2z^2)^k}=\frac{e^{z^2}}{2z}\left( 1+\frac{1}{2z^2}+\frac{3}{4z^4}+\frac{15}{8z^6}+...\right).
\label{1.8}
\end{eqnarray}
Thus for arbitrary $q$ we see that $\bar{\psi}_0(q)=e^{-q^2m\omega/2\hbar}f(q)$ is an odd function of $q$. 

Since the standard ground state eigenfunction $\psi_0=e^{-q^2m\omega/2\hbar}$ is an even function of $q$ it follows that $\int_{-\infty}^{\infty}dq \psi^*_0(q)\bar{\psi}_0(q)$ is zero. The two eigenfunctions are thus orthogonal, just as degenerate eigenfunctions should be.   Thus by construction we have shown that the simple harmonic oscillator has solutions that grow far more rapidly at spatial infinity than the oscillator potential itself, solutions that can thus escape from the oscillator altogether.

We shall address this issue below, but note here that this would appear to be a general feature of potentials that grow as a power at infinity (such as  the linear one used in charmonium studies that is  thought to confine quarks, with the confining solution being the $Ai$ Airy function and diverging one being the $Bi$ Airy function).

On having identified the $f(q)$ solution we can find yet another exact solution to the Schr\"odinger equation, one that is not an energy eigenstate of the oscillator at all, as would have to be the case since a second-order energy eigenvalue  equation  cannot have more than two  solutions for any given energy eigenvalue. 

To find this third solution we introduce
\begin{eqnarray}
\hat{\psi}(q,t)=e^{-iE_0 t/\hbar}e^{-q^2m\omega/2\hbar}\left[ f(q)t+ig(q)\right],
\label{1.9}
\end{eqnarray}
and find that it obeys the Schr\"odinger equation  if 
\begin{eqnarray}
&&-\frac{\hbar^2}{2m}\left[f^{\prime\prime}-\frac{2qm\omega}{\hbar}f^{\prime}\right]=0, \qquad f(q)=\int_0^q dy e^{y^2m\omega/\hbar},\qquad -\frac{\hbar^2}{2m}\left[g^{\prime\prime}-\frac{2qm\omega}{\hbar}g^{\prime}\right]=\hbar f(q),
\nonumber\\
&&g^{\prime}(q)=-\frac{2m}{\hbar}e^{q^2m\omega/\hbar}\int_0^qdy e^{-y^2m\omega/\hbar}f(y),\quad g(q)=-\frac{2m}{\hbar}\int_0^qdye^{y^2m\omega/\hbar}\int_0^ydz e^{-z^2m\omega/\hbar}f(z).
\nonumber\\
\label{1.10}
\end{eqnarray}
Since $f(q)$ is an odd function of $q$, from (\ref{1.10}) it follows that $g(q)$ is an odd function of $q$ also, and with $f(q)\rightarrow(\hbar/2qm\omega)e^{q^2m\omega/\hbar}$, we find that $g(q)$ has  asymptotic limit  \cite{Mannheim2}
\begin{eqnarray}
g(q)\rightarrow -\frac{\hbar e^{q^2m\omega/\hbar} {\rm ln}q^2}{4m \omega^2 q},\qquad e^{-q^2m\omega/2\hbar}g(q)\rightarrow -\frac{\hbar e^{q^2m\omega/2\hbar} {\rm ln}q^2}{4m \omega^2q}.
\label{1.11}
\end {eqnarray}
Thus by explicit construction we have shown that the oscillator Schr\"odinger equation has a non-normalizable, non-stationary, solution that grows linearly in $t$. Since it is also an odd function of $q$ it is also orthogonal to the standard oscillator eigenfunction $\psi_0(q)=e^{-q^2m\omega/2\hbar}$. 

\medskip

\subsection{The square well}
\medskip

Consider a three-dimensional, spherically-symmetric, finite depth square well potential $$V(r<a)=0, \qquad V(r>a)=V_0,$$ where $V_0$ is real and positive and $a$ is the radius of the well. With $$E=\hbar^2 K^2/2m,\quad E-V_0=\hbar^2k^2/2m,$$ the radial $\ell=0$ wave functions are given by $$R_0(r<a)=A \sin(Kr)/r,\qquad R_0(r>a)=B\sin(kr+\delta)/r$$ with phase shift $\delta$. Continuity of  the wave function and its derivative at $r=a$ lead to
\begin{eqnarray}
A \sin(Ka)=B\sin(ka+\delta),~ A K\cos(Ka)=Bk\cos(ka+\delta),~K\tan(ka+\delta)=k\tan(Ka).
\label{5.1}
\end{eqnarray}
Bound states that  lie in the well have real $0<E<V_0$, with  incoming and outgoing scattering waves having positive, real $E>V_0$. The scattering amplitude and phase shift take the form
\begin{eqnarray}
f(E)=e^{i\delta}\sin\delta&=& \frac{\tan\delta}{1-i\tan\delta}=\frac{ka\tan(Ka)-Ka\tan(ka)}{(ka\tan(Ka)+iKa)(\tan(ka)-i)},
\nonumber\\
 \tan\delta&=& \frac{k\tan(Ka)-K\tan(ka)}{k\tan(Ka)\tan(ka)+K},
\label{5.5}
\end{eqnarray}
to thus give a pole in the complex $E$ plane when 
\begin{eqnarray}
\frac{ka\tan(Ka)}{Ka}=-i,\qquad  \sin(Ka)=-\frac{iK}{(k^2-K^2)^{1/2}}=\left(\frac{E}{V_0}\right)^{1/2}.
\label{5.6}
\end{eqnarray}
We shall discuss this solution below. 

Real energy solutions that obey 
\begin{eqnarray}
 \sin(Ka)=\left(\frac{E}{V_0}\right)^{1/2}, \qquad E=\frac{\hbar^2 K^2}{2m},\qquad E-V_0=\frac{\hbar^2 k^2}{2m},
\label{5.6a}
\end{eqnarray}
are the standard bound state solutions if $E<V_0$. However, it is also possible to have a solution when $E$ is at the scattering threshold, i.e.,  $E=V_0$, though for this to happen  $V_0$ has to obey $\sin((2mV_0/\hbar^2)^{1/2}a)=1$, i.e., obey any of the conditions  
\begin{eqnarray}
V_0=\frac{\pi^2\hbar^2}{8ma^2}, ~~ \frac{9\pi^2\hbar^2}{8ma^2},~~~\frac{25\pi^2\hbar^2}{8ma^2},\ldots
\label{5.11}
\end{eqnarray}
These conditions require very specific values for $V_0$. We recall that for the square well we need $V_0>\pi^2\hbar^2/8m a^2$ in order to form the first square-well bound state, and then $V_0>9\pi^2\hbar^2/8m a^2$ in order to form a second bound state, and so on. Thus when $V_0=\pi^2\hbar^2/8m a^2$,  $V_0=9\pi^2\hbar^2/8m a^2$ and so on, bound states can just be formed right at the top of the well, i.e., right at the scattering threshold.

Since $k=0$ when $E=V_0$ the relevant wave function outside the well  is of the form $1/r$ (the $k=0$ limit of $\sin(kr+\delta)/r$), with the full wave function that satisfies the boundary conditions being  the energy eigenstate with $E=V_0$, viz.  \cite{Mannheim1}
\begin{eqnarray}
\psi_1(r<a,t)&=&\frac{A_1e^{-iV_0t/\hbar}\sin((2mV_0/\hbar^2)^{1/2}r)}{r},\qquad \psi_1(r>a,t)=\frac{B_1e^{-iV_0t/\hbar}}{r},
\nonumber\\
A_1\sin((2mV_0/\hbar^2)^{1/2}a)&=&B_1,
\nonumber\\
\cos((2mV_0/\hbar^2)^{1/2}a)&=&0,\qquad V_0=\frac{\pi^2\hbar^2}{8ma^2}, ~~ \frac{9\pi^2\hbar^2}{8ma^2},~~~\frac{25\pi^2\hbar^2}{8ma^2},\ldots
\label{5.12}
\end{eqnarray}
\bigskip 
This solution is accompanied by a second solution that grows linearly in  time  \cite{Mannheim1}:
\begin{eqnarray}
\psi_2(r<a,t)&=&A_2e^{-iV_0t/\hbar}\left(\frac{\sin((2mV_0/\hbar^2)^{1/2}r)t}{r}+\frac{im\cos((2mV_0/\hbar^2)^{1/2}r)}{(2mV_0)^{1/2}}\right),
\nonumber\\
\psi_2(r>a,t)&=&B_2e^{-iV_0t/\hbar}\left(\frac{t}{r}-\frac{im(r-a)}{\hbar}\right),\qquad A_2\sin((2mV_0/\hbar^2)^{1/2}a)=B_2,
\nonumber\\
\cos((2mV_0/\hbar^2)^{1/2}a)&=&0,\qquad V_0=\frac{\pi^2\hbar^2}{8ma^2}, ~~ \frac{9\pi^2\hbar^2}{8ma^2},~~~\frac{25\pi^2\hbar^2}{8ma^2},\ldots
\label{5.13}
\end{eqnarray}
This solution obeys the Schr\"odinger equation and boundary conditions but is not an energy eigenstate.

\medskip
\subsection{One more surprise in the square well scattering sector}
\medskip

Again with 
\begin{eqnarray}
\sin(Ka)=\left(\frac{E}{V_0}\right)^{1/2},
\label{5.7}
\end{eqnarray}
we note that for any solutions with $E>V_0$ the energy $E$ would have to be complex. To explore the structure of the scattering sector solutions  \cite{Mannheim1,Mannheim3} we set $E=(\mu+i\nu)^2=\mu^2-\nu^2+2i\mu\nu$,  $(2m/\hbar^2)^{1/2}a=\gamma$, $Ka=\gamma(\mu+i\nu)$ and obtain
\begin{eqnarray}
\sin(\gamma(\mu+i\nu))=\frac{(\mu+i\nu)}{V_0^{1/2}},~~ \tan(\gamma(\mu+i\nu))=\frac{(\mu+i\nu)}{(V_0-(\mu+i\nu)^2)^{1/2}}=\frac{(\mu+i\nu)}{i[(\mu+i\nu)^2-V_0]^{1/2}}.
\label{5.9}
\end{eqnarray}
Above threshold the real part of $E$ is greater than $V_0$, so that $\mu^2-\nu^2-V_0>0$. This is reflected in the second form for $\tan(\gamma(\mu+i\nu))$ given in (\ref{5.9}). For any solution to the  sine equation with a given  $\nu$  there is another solution with $-\nu$. However, the tangent equation only has a solution for one sign of $\nu$. To show this explicitly we numerically evaluate the tangent equation in a specific case, namely  with $V_0=4$. On setting $\gamma=1$ for simplicity we introduce the quantity $T(\mu,\nu,V_0)=\tan(\gamma(\mu+i\nu))+i(\mu+i\nu)/[(\mu+i\nu)^2-V_0]^{1/2}$, a quantity that  is required to be zero in a solution. On taking $\mu$ to be positive we find that  \cite{Mannheim3}

$$T(7.582,+2.047,4)=0.036+2.058 i, \qquad T(7.582,-2.047,4)=0.$$  

\noindent
Thus there is only a solution when $\nu$ is negative. In such a solution $2\mu\nu$ is negative, and thus the imaginary part of $E$ is negative. We can set the energy eigenvalue to be $E_0-i\Gamma$ with $E_0$ and $\Gamma$ both being positive, with the mode thus decaying with wave function $e^{-iE_0t-\Gamma t}$.  We thus establish that despite its real potential the square well Hamiltonian has complex eigenvalues. If we give $\tan \delta$ a Breit-Wigner form and set $\tan\delta=\Gamma/(E_0-E)$,  a condition that is consistent with our $\tan\delta(E=E_0-i\Gamma)=-i$ complex pole requirement, we find that $f(E)$ as given in  (\ref{5.5}) takes the form 
\begin{eqnarray}
f(E)=\frac{\Gamma}{E_0-E-i\Gamma},\quad \vert f(E)\vert^2=\frac{\Gamma^2}{(E_0-E)^2+\Gamma^2},
\label{5.5c}
\end{eqnarray}
to thus give a resonance in the real energy cross section. In \cite{Mannheim3} we show that there is actually an infinite number of positive $\mu$, negative $\nu$ solutions to (\ref{5.9}) for a given $V_0$, with the $\mu=7.582$, $\nu=-2.047$, $V_0=4$ solution being the $V_0=4$ solution with the smallest positive $\mu$. Another $V_0=4$ solution is given in \cite{Mannheim3}, and it is of the form $\mu=20.272$, $\nu=-3.018$.

To determine the radial dependence of each mode we note that the $r>a$ radial wave function can be written as 
\begin{eqnarray}
\frac{\sin(kr+\delta)}{r}=\frac{\cos\delta}{2r}[e^{ikr}(\tan\delta -i)+e^{-ikr}(\tan\delta+i)].
\label{3.8c}
\end{eqnarray}
With $k=k_R+ik_I$ the $r>a$ radial $\tan\delta =-i$ wave function is given by $e^{ik_Rr-k_Ir}/r$,  to thus be outgoing when $k_R>0$. Then with $K=K_R+iK_i$ the full  wave function is given by 
the outgoing 
\begin{eqnarray}
\psi_{outg}(r<a,t)=A\frac{\sin((K_R+iK_I)r)}{r}e^{-iE_0t-\Gamma t}, \quad \psi_{outg}(r>a,t)=C\frac{e^{ik_Rr- k_Ir}}{r}e^{-iE_0t- \Gamma t},
\label{3.17e}
\end{eqnarray}
where we  have set  $C=-i\cos\delta B$ (as per (\ref{3.8c})). With $E=(\hbar^2/2m)k^2+V_0$ outside the well and $E=(\hbar^2/2m)K^2$ inside, the imaginary part of $E$ is given by $E_I=(\hbar^2/m)k_Rk_I=(\hbar^2/m)K_RK_I$. Thus for $k_R>0$, $K_R>0$ modes of the form $E_0-i\Gamma$, we see that $k_I$ and $K_I$ are negative. Such $k_I<0$ modes thus diverge exponentially in space at large $r$ even though they decay exponentially in time. Modes of this form are known as Gamow vectors, and we will address the exponentially growing radial behavior below. The interesting feature of our analysis here is that such complex Gamow vectors occur as eigenmodes of the real potential square well Hamiltonian, something that had not previously been noted in the literature.

In addition, we note that due to real energy continuum scattering the $f(E)$ scattering amplitude has a branch cut along the real energy axis in the complex energy plane that starts at threshold. This continuum exhibits real energy resonances in the $\vert f(E)\vert^2$ cross section when $\tan\delta=\infty$, i.e., when according to (\ref{5.5}) $k\tan(Ka)\tan(ka)+K=0$. These resonances are very different from the ones associated with (\ref{5.9})  as those are due to complex energy poles in the complex energy plane where $\tan\delta =-i$, and not to real energy continuum solutions to $k\tan(Ka)\tan(ka)+K=0$ where $\tan\delta=\infty$. In the standard Breit-Wigner analysis it is the continuum resonances that are characterized by a Breit-Wigner form, a form that is then continued into the complex plane. In \cite{Mannheim3} we have shown that the Breit-Wigner form is not actually a good description of the real energy continuum $\tan\delta$ as given in (\ref{5.5}) (it can even produce resonances with an inferred negative width), and that its continuation into the complex plane does not yield a pole that is an energy eigenvalue of the square well Hamiltonian. However, the Breit-Wigner description is recovered through the above $\mu,\nu$ complex energy poles at $E_0-i\Gamma$ that are eigenmodes of the Hamiltonian. This is necessary if we wish to associate resonances with physical particles since they then would be eigenstates of the scattering Hamiltonian.

We will discuss the implications of $PT$ symmetry below, noting now that the square well Hamiltonian has such a symmetry (it is actually both $P$ and $T$ symmetric). Thus for every mode there is a $PT$ conjugate eigenmode. $E_0$ and $\Gamma$  do not change sign under time reversal, while $i$ and $t$ do. Similarly $k_R$, $k_I$, $K_R$ and $K_I$  do not change sign either, and under parity neither does the radial  $r$. The $PT$ conjugate of $\psi_{outg}$ is thus given by  \cite{Mannheim3}
\begin{eqnarray}
\psi^{(c)}_{outg}(r<a,t)=A^*\frac{\sin((K_R-iK_I)r)}{r}e^{-iE_0t+\Gamma t},~~ \psi^{(c)}_{outg}(r>a,t)=C^*\frac{e^{-ik_Rr- k_Ir}}{r}e^{-iE_0t+ \Gamma t}.
\label{3.18d}
\end{eqnarray}
It is an exact eigenstate of the square well Hamiltonian. However it grows exponentially in time, since $\Gamma$ is still positive, while also growing exponentially in space since $k_I$ is still negative. With $k_R$ still being positive the mode is an ingoing mode, and thus does appear in $f(E)$ but in the time reversed $f(E)$. Nonetheless, it does appear in the eigenspectrum of the square well Hamiltonian with the square well thus possessing a complex conjugate pair of energy eigenvalues, viz. $E_0-i\Gamma$ and $E_0+i\Gamma$. This can be understood from the secular equation $\vert H-\lambda I\vert=0$ that determines energy eigenvalues. Specifically, with the square well $H$ being real the secular equation is also real. Solutions can thus be real or in complex conjugate pairs.
In our discussion of $PT$ symmetry below we will discuss its associated pseudo-Hermiticity. This will enable us to take care of and control all exponential behavior.
\medskip
\subsection{Connection to modes that have a linear in  time behavior}
\medskip

Given the two complex conjugate pair solutions we can understand  \cite{Mannheim3} the linear in time behavior we have found. Specifically, in the $\Gamma \rightarrow 0$ limit we have 
\begin{eqnarray}
\frac{(e^{-i(E_0-i\Gamma) t}+e^{-i(E_0+i\Gamma) t})}{2}\rightarrow e^{-iE_{0} t}, \qquad \frac{(e^{-i(E_0-i\Gamma) t}-e^{-i(E_0+i\Gamma) t})}{-2\Gamma} \rightarrow te^{-iE_{0} t}.
\label{4.10}
\end{eqnarray}
Even while the $E_0-i\Gamma$ and $E_0+i\Gamma$ modes are both separately eigenstates of the Hamiltonian, linear combinations of them are not, with only their sum collapsing onto an eigenstate in the $\Gamma \rightarrow 0$ limit, but not their difference as divided by $-2\Gamma$.

With $k=(2m(E-V_0))^{1/2}/\hbar$ the scattering amplitude 
\begin{eqnarray}
f(E)=e^{i\delta}\sin\delta= \frac{\tan\delta}{1-i\tan\delta}=\frac{ka\tan(Ka)-Ka\tan(ka)}{(ka\tan(Ka)+iKa)(\tan(ka)-i)},
\label{5.5a}
\end{eqnarray}
has a complex $E$ plane branch point at the $E=V_0$ threshold, just as it should. At threshold we have $\mu+i\nu=V_0^{1/2}$, so that $\mu=V_0^{1/2}$, $\nu=0$,  to thus have just one energy solution, viz. $E=V_0$, but only if $V_0$ is such that $\sin((2mV_0/\hbar^2)^{1/2}a)=1$ since $\sin(Ka)=(E/V_0)^{1/2}$. Thus at threshold for such specific $V_0$ the two members of the $E>V_0$ complex conjugate pair collapse onto just one energy. This is characteristic of the exceptional points that appear when the Hamiltonian becomes of non-diagonalizable, and thus manifestly non-Hermitian,  Jordan-block form and loses an eigenstate, with the other state becoming non-stationary. Again  this is something not  considered in the literature, even though the square well problem is one hundred  years old. We shall return to exceptional points below.

Having identified the various solutions of interest to us we turn now to a discussion of their significance. As we will see, things are not quite  so straightforward as they may seem.
\medskip

\section{THE $f(q)$ SECTOR}
\label{S2}

\medskip
To explore  the nature of the simple harmonic oscillator  $f(q)$ solutions we introduce the standard creation and annihilation operators
\begin{eqnarray}
\hat{q}&=&\left(\frac{\hbar}{2m\omega}\right)^{1/2}(a+a^{\dagger}),~~ \hat{p}=i\left(\frac{\hbar m\omega}{2}\right)^{1/2}(a^{\dagger}-a),~~
[a,a^{\dagger}]=1,~~ \hat{H}=\left(a^{\dagger}a+\frac{1}{2}\right)\hbar \omega,
\nonumber\\
a&=&\left(\frac{m\omega}{2\hbar}\right)^{1/2}\hat{q}+i\left(\frac{1}{2\hbar m\omega}\right)^{1/2}\hat{p},~~ a^{\dagger}=\left(\frac{m\omega}{2\hbar}\right)^{1/2}\hat{q}-i\left(\frac{1}{2\hbar m\omega}\right)^{1/2}\hat{p}.
\label{2.1}
\end{eqnarray}
The standard vacuum $\vert \Omega \rangle$ is defined as the state that obeys $a\vert \Omega \rangle=0$, $\hat{H}\vert \Omega \rangle =(\hbar\omega/2)\vert \Omega \rangle$. Its spatial wave function obeys

$$\langle q\vert a\vert \Omega\rangle=\left[\left(\frac{m\omega}{2\hbar}\right)^{1/2}q+\left(\frac{\hbar}{2 m\omega}\right)^{1/2}\frac{d}{dq}\right]\psi_0(q)=0,\qquad \psi_0(q)=e^{-q^2m\omega/2\hbar}.$$
So whatever the $\bar{\psi}_0(q,t)=e^{-iE_0t/\hbar}e^{-q^2m\omega/2\hbar}f(q)$, $f(q)=(\hbar/m\omega)^{1/2}{\rm erfi}((m\omega/\hbar)^{1/2}q)$  wave function might be, it is not associated with the vacuum that $a$ annihilates.

\bigskip
We thus introduce  a different vacuum $\vert \bar{\Omega} \rangle$ for  the $f(q)$ sector. Since it is degenerate in energy with the standard $\vert \Omega \rangle$ and has energy $\hbar\omega/2$ it obeys 
\begin{eqnarray}
\hat{H}\vert \bar{\Omega} \rangle =\left(a^{\dagger}a+\frac{1}{2}\right)\hbar \omega= \frac{\hbar\omega}{2}\vert \bar{\Omega} \rangle.
\label{2.2}
\end{eqnarray}
Since it is distinct from the standard $\vert \Omega \rangle$ it cannot be annihilated by $a$. Instead it must be annihilated by $a^{\dagger}a$, i.e., it must obey
\begin{eqnarray}
a^{\dagger}a\vert \bar{\Omega} \rangle =0.
\label{2.3}
\end{eqnarray}
It is thus this condition that defines the $f(q)$ sector. For energy eigenvalue $E=(1/2)\hbar \omega$ the wave function is given by $\langle q\vert a^{\dagger} a\vert \bar{\Omega}\rangle=\langle q\vert (\hat{H}/\hbar\omega-1/2)\vert \bar{\Omega}\rangle=0$, which is the Schr\"odinger equation condition for $\bar{\psi}_0(q,t)$.

To see the relation of the $\vert \bar{\Omega} \rangle$ vacuum to the standard $\vert \Omega \rangle$ vacuum, on recalling that  $\int_{-\infty}^{\infty}dq \psi^*_0(q)\bar{\psi}_0(q)=0$ we evaluate
\begin{eqnarray}
\langle \Omega  \vert \bar{\Omega} \rangle= \int _{-\infty}^{\infty}dq \langle \Omega\vert q\rangle \langle q   \vert \bar{\Omega} \rangle=\int _{-\infty}^{\infty}dq \psi_0^*(q)\bar{\psi}_0(q)=0.
\label{2.4}
\end{eqnarray}
The two vacua are thus orthogonal to each other, as is to be expected since they are associated with states that are degenerate in energy. 
However, there are 
actually two realizations to $\langle \Omega  \vert \bar{\Omega} \rangle=0$, either $\vert \bar{\Omega} \rangle$ and $\vert \Omega\rangle$ are two orthogonal vectors in the same Hilbert space, or they are vectors in totally different Hilbert spaces altogether and there is no meaning to the matrix element $\langle \Omega  \vert \bar{\Omega} \rangle$. 
We shall see that it is the latter option that is the case, and shall show this in the following by proceeding with the former option and reaching a contradiction.

To reach such a contradiction we begin by noting that in analog to  the standard case the first excited state in the $f(q)$ sector is given by $a^{\dagger}\vert \bar{\Omega}\rangle$ since 
\begin{eqnarray}
\hat{H}a^{\dagger} \vert \bar{\Omega} \rangle= \left(a^{\dagger}a+\frac{1}{2}\right)\hbar \omega a^{\dagger}\vert \bar{\Omega} \rangle=\frac{1}{2}\hbar \omega a^{\dagger}\vert \bar{\Omega} \rangle+a^{\dagger}(1+a^{\dagger}a)\hbar \omega \vert \bar{\Omega} \rangle=\frac{3\hbar\omega}{2}a^{\dagger} \vert \bar{\Omega} \rangle.
\label{2.5}
\end{eqnarray}
We thus duplicate the standard treatment since it does not matter whether $a$ or $a^{\dagger} a$ annihilates the vacuum.

While this pattern duplicates the standard treatment for the general  $(a^{\dagger})^{ n} \vert \bar{\Omega} \rangle$ with it being an energy eigenstate with energy eigenvalue $(n+1/2)\hbar \omega$, there are some differences  for the eigenfunctions. 

To determine the first excited state eigenfunction $\langle q \vert a^{\dagger}\vert \bar{\Omega}\rangle=\bar{\psi}_1(q)$ we use the differential representation of $a^{\dagger}$ and evaluate
\begin{eqnarray}
\bar{\psi}_1(q)&=&\left[\left(\frac{m\omega}{2\hbar}\right)^{1/2}q-\left(\frac{\hbar}{2m\omega}\right)^{1/2}\frac{d}{d q}\right]\bar{\psi}_0(q)
\nonumber\\
&=&\left[\left(\frac{m\omega}{2\hbar}\right)^{1/2}q-\left(\frac{\hbar}{2m\omega}\right)^{1/2}\frac{d}{d q}\right]\left[e^{-q^2m\omega/2\hbar}\int_0^q dx e^{x^2m\omega/\hbar}\right]
\nonumber\\
&=&\left(\frac{2m\omega}{\hbar}\right)^{1/2}qe^{-q^2m\omega/2\hbar}\int_0^q dx e^{x^2m\omega/\hbar}-\left(\frac{\hbar}{2m\omega}\right)^{1/2}e^{q^2m\omega/2\hbar},
\label{2.6}
\end{eqnarray}
and one can readily check that it does indeed obey the Schr\"odinger equation with the requisite $3\hbar \omega/2$ eigenvalue.

Like  $\bar{\psi}_0(q)$, $\bar{\psi}_1(q)$ is also not normalizable. However, unlike the standard relation $\psi_1(q)=\langle q\vert a^{\dagger}\vert \Omega\rangle=(2m\omega/\hbar)^{1/2}qe^{-q^2m\omega/2\hbar}$, $\bar{\psi}_1(q)$ is not given by the  Hermite polynomial $H_1(q)=q$ as multiplied by  $\bar{\psi}_0(q)$. Moreover, this is not even the case asymptotically since $$\bar{\psi}_1(q)\rightarrow (\hbar/2m\omega)^{3/2}e^{q^2m\omega/2\hbar}/q^2\sim \bar{\psi}_0(q)/q, $$ i.e., asymptotically $\bar{\psi}_1(q)$ is  given as $\bar{\psi}_0(q)$ divided by  $q$ and not as $\bar{\psi}_0(q)$ multiplied by  $q$.

However, since  $\bar{\psi}_1(q)$ is an even function of $q$ (it is constructed as an odd derivative of the even  $\bar{\psi}_0(q)$), and since the standard  $\psi_1(q)$ is an odd function  of $q$, it follows that $\int_{-\infty}^{\infty}dq \psi^*_1(q)\bar{\psi}_1(q)=0$, with the two first excited states being orthogonal to each other, just as should be the case for  states that are degenerate in energy. This same pattern then repeats for all the higher excited states.

Orthogonality between states with different energy eigenvalues would appear to be standard, since if we define left- and right-eigenvectors $\langle L\vert$ and $\vert R\rangle$ of $\hat{H}$ with respective eigenvalues $E_L$ and $E_R$ (when acting to the right $E=i\hbar\overrightarrow{\partial_t}$, $p=-i\hbar\overrightarrow{\partial_x}$, and when acting to the left $E=-i\hbar\overleftarrow{\partial_t}$, $p=i\hbar\overleftarrow{\partial_x}$)
 we obtain 
 $$\langle L\vert\hat{H}\vert R\rangle=E_L\langle L\vert R\rangle=E_R\langle L\vert R\rangle,$$
 so that it would appear that $\langle L\vert R\rangle$ is zero for any $E_L\neq E_R$.  Hence all the states built out of the $\vert \bar{\Omega}\rangle$ vacuum would appear to be orthogonal to all of the states built out of the standard $\vert \Omega\rangle$ vacuum. 

However, before we can draw such a conclusion we need to check whether the general $\langle L\vert R\rangle$ is in fact zero for states with $E_R\neq E_L$. To this end we choose a convenient pair, namely the first excited standard state in the $\vert\Omega\rangle$ sector  and the ground state in  the $\vert \bar{\Omega} \rangle$ sector, so chosen since both have even wave functions, so their overlap is not automatically zero. On dropping all irrelevant factors we obtain
\begin{eqnarray}
&&\langle \psi_1\vert\bar{\psi}_0\rangle=\int_{-\infty}^{\infty}dq \psi^*_1(q)\bar{\psi}_0(q)=\int_{-\infty}^{\infty}dq qe^{-q^2/2}e^{-q^2/2}\int_0^q dy e^{y^2}=-\frac{1}{2}\int_{-\infty}^{\infty}dq \frac{de^{-q^2}}{dq}\int_0^q dy e^{y^2}
\nonumber\\
&&=-\frac{1}{2}\left[e^{-q^2}\int_0^q dy e^{y^2}\right]\bigg{|}^{\infty}_{-\infty}+ \frac{1}{2}\int_{-\infty}^{\infty}dq e^{-q^2} e^{q^2}=-\frac{1}{2}\left[e^{-q^2}\frac{e^{q^2}}{q}\right]\bigg{|}^{\infty}_{-\infty}+ \frac{1}{2}\int_{-\infty}^{\infty}dq 
\nonumber\\
&&=\frac{1}{2}\int_{-\infty}^{\infty}dq =\infty.
\label{2.7}
\end{eqnarray}
Thus rather than be zero the overlap is infinite.

Thus while the relation $\langle L\vert\hat{H}\vert R\rangle=E_L\langle L\vert R\rangle=E_R\langle L\vert R\rangle$ would appear to be correct, it cannot be  applied for any  $\langle L\vert R\rangle$ that is infinite. Thus the  states in the $\vert\Omega\rangle$ sector and the states in the $\vert \bar{\Omega} \rangle$ sector cannot be connected by $\hat{H}$. Thus the two sets of states must exist in completely separate Hilbert spaces, with each one having its own Hamiltonian (viz. $\sum \vert n\rangle E_n\langle n\vert$ and $\sum \vert \bar{n}\rangle E_n\langle \bar{n}\vert$), even though they are identical in form. The sectors built on   $\vert\Omega\rangle$ and  $\vert \bar{\Omega} \rangle$ are thus associated  with inequivalent representations of the commutation algebra associated with the $\hat{q}$, $\hat{p}$ and $\hat{H}$ operators. To handle the spatial divergences associated with the $\vert \bar{\Omega} \rangle$ sector, in the following we shall use the techniques of $PT$ theory.

However, before doing so we note that we find a similar pattern in the negative energy sector, where there is a familiar  non-normalizable state 
$\Psi_0(q)=e^{q^2m\omega/2\hbar}$ with energy $E=-(1/2)\hbar\omega$.
While the negative energy eigenstate $\Psi_0(q)=e^{q^2m\omega/\hbar}$ grows exponentially just like the positive energy $\bar{\psi}_0(q)$, it belongs to a sector built on a vacuum $\vert \varpi\rangle$ that  $a^{\dagger}$ annihilates -- viz. negative energy states propagating forward in time, with the wave function  obeying

$$\langle q\vert a^{\dagger}\vert \varpi\rangle=\left[\left(\frac{m\omega}{2\hbar}\right)^{1/2}q-\left(\frac{\hbar}{2m\omega}\right)^{1/2}\frac{d}{d q}\right]\Psi_0(q)=0,\qquad \Psi_0(q)=e^{q^2m\omega/2\hbar}.$$
The  $\vert \bar{\Omega}\rangle$ and $\vert \varpi\rangle$ vacua are distinct from each other and belong to completely different Hilbert spaces, one annihilated by $a^{\dagger} a$ and the other by $a^{\dagger}$.

Since the $\Psi_0(q)$  state  is a solution to a second-order derivative equation there must be another solution that is degenerate with it in energy. Its form is \cite{Mannheim2}
\begin{eqnarray}
&&\overline{\Psi}_0(q)=e^{q^2m\omega/2\hbar}F(q),\quad
-\frac{\hbar^2}{2m}\left[F^{\prime\prime}+\frac{2qm\omega}{\hbar}F^{\prime}\right]=0, \quad F^{\prime}(q)=e^{-q^2m\omega/\hbar}
\nonumber\\ 
&&F(q)=\left(\frac{\hbar}{m\omega}\right)^{1/2}\left[-\theta(q)\int_{q(m\omega/\hbar)^{1/2}}^{\infty}dye^{-y^2}
+\theta(-q)\int_{-q(m\omega/\hbar)^{1/2}}^{\infty}dye^{-y^2}\right],
\label{2.10a}
\end{eqnarray}
with asymptotic behavior
\begin{eqnarray}
 \overline{\Psi}_0(q)\rightarrow -\frac{\hbar}{2qm\omega} e^{-q^2m\omega/2\hbar}.
\label{2.11a}
\end{eqnarray}
And this second state is normalizable. Just as the standard negative energy $\Psi_0(q)$ state is associated with a vacuum $\vert \varpi\rangle$ that $a^{\dagger}$ annihilates, viz. $a^{\dagger}\vert \varpi\rangle=0$, the $\overline{\Psi}_0(q)$ state is associated with a vacuum $\vert \overline{\varpi}\rangle$ that $aa^{\dagger}$ annihilates, viz. $aa^{\dagger}\vert \overline{\varpi}\rangle=0$. Since  $\overline{\Psi}_0(q)$ is normalizable we cannot use any normalizability criterion to reject it. But we can nonetheless reject it since it leads to an energy spectrum that is unbounded from below.

All of the various  positive and negative energy sectors that we have encountered are in different Hilbert spaces, so that in total there are actually four inequivalent, non-overlapping, representations of the harmonic oscillator commutation algebra, as based on vacua annihilated by $a$, $a^{\dagger} a$, $a^{\dagger}$ or $aa^{\dagger}$ \cite{Mannheim2}. 
\medskip
\section{ANTILINEAR $PT$ SYMMETRY}
\label{S3}
\medskip
Through a whole host of $PT$ symmetry papers (spearheaded by Bender starting in 1998,  see e.g. \cite{Bender1998,Bender1999,Mostafazadeh2002,Bender2002,Bender2007,Makris2008,Bender2008a,Bender2008b,Guo2009,Bender2010,Special2012,Theme2013,ElGanainy2018,Mannheim2018a,
Bender2018,Fring2021}, and  with well over 16,000 peer-reviewed published $PT$ symmetry papers having now accumulated since then), antilinear symmetry has been found to be  intrinsic to fundamental  theory.

The key relevant feature of $PT$ symmetry is that time reversal is an antilinear operator, viz. an operator that conjugates numbers as well as operators, so as to preserve $id/dt$. Hermitian conjugation also effects complex conjugation, and thus antilinear conjugation acts quite like Hermitian conjugation, but it goes a lot further as it generalizes Hermiticity, i.e., it  includes Hermitian conjugation as a special case.

$PT$ symmetry  studies have been triggered by the realization that while Hermiticity of a Hamiltonian requires real eigenvalues, there is no converse theorem that says that if a Hamiltonian is not Hermitian then at least one of  its eigenvalues must be complex. The first such paper on this topic \cite{Bender1998} actually showed that all the energy eigenvalues of the manifestly non-Hermitian $H=p^2+ix^3$ are real.

Hermiticity is only sufficient to guarantee real eigenvalues but not necessary.

A necessary condition has been identified in the literature, namely that a Hamiltonian have an antilinear symmetry. This was shown first for finite-dimensional quantum systems \cite{Bender2010}, and then for infinite-dimensional quantum field theory \cite{Mannheim2018a}.

Unlike Hermiticity, we can always ascribe a notion of a symmetry to operators because a symmetry is a property of the operators themselves regardless of which states they might operate on.

For our purposes here the harmonic oscillator and the square well have this $PT$ symmetry -- under $P$ both $p$ and $q$ are odd, under $T$ we have $p=dq/dt$ is odd, $q$ is even, $i$ is odd, while $V_0$ is both $P$ even and $T$ even. Thus  $p^2+x^2$ and $p^2+V_0$ are $PT$ even (as is $p^2+ix^3$).

If we introduce some general antilinear operator $A$ that commutes with $H$ and consider a Hamiltonian  with eigenvalues $E$ and eigenfunctions $e^{-iEt}\vert \phi\rangle$ that obey $H\vert \phi \rangle=E\vert \phi\rangle$ we obtain
\begin{eqnarray}
HA\vert \phi\rangle=AH\vert \phi\rangle=AE\vert \phi\rangle=E^*A\vert \phi\rangle.
\label{5.1a}
\end{eqnarray}
Thus for every eigenvalue $E$ with eigenvector $\vert \phi\rangle$ there is an eigenvalue $E^*$ with eigenvector $A\vert \phi\rangle$. 
Thus as first noted by Wigner in his study of time reversal invariance \cite{Wigner1960}, antilinear symmetry implies that energy eigenvalues are either real or in complex conjugate pairs. 

In  \cite{Mannheim2018a} the converse was shown, namely that if the energy eigenvalues are either real or in complex conjugate pairs and the eigenspectrum is complete, then the Hamiltonian must have an antilinear symmetry.

In  \cite{Mannheim2018a} it was shown that if the eigenspectum of $H$ is complete then antilinear symmetry is a necessary condition for real eigenvalues, with the necessary and sufficient condition being that $AH=HA$ and that every eigenstate of $H$  also be an eigenstate of $A$.

If the eigenvalues are complex then  $A$ transforms the eigenfunctions of the complex conjugate energy pair into each other.

For our purposes here the harmonic oscillator and square well have this $PT$ symmetry. $PT$ is thus the unifying feature for all sectors, with Hermiticity failing in sectors where eigenfunctions grow linearly or exponentially in time.

\medskip
\subsection{Probability conservation}
\medskip

Antilinear symmetry is also the necessary condition for probability conservation, with  Hermiticity only being sufficient but not necessary. Specifically, with the Hamiltonian $H$, Hermitian or not,  always being the time evolution generator according to $U(t)=e^{-iHt}$, for a general not necessarily Hermitian $H$  we obtain 
\begin{eqnarray}
\langle \psi(t)\vert \psi(t)\rangle=\langle \psi(t=0)\vert U^{\dagger}(t)U(t)\vert \psi(t=0)=\langle \psi(t=0)\vert e^{+iH^{\dagger}t}e^{-iHt}\vert \psi(t=0)\rangle.
\label{5.2}
\end{eqnarray}
Thus the standard Dirac norm $\langle \psi(t)\vert \psi(t)\rangle$ is not preserved in time if $H$ is not Hermitian, with Hermiticity only being able to secure probability conservation if the norm is the standard Dirac norm. However, that does not mean that there is no other appropriate inner product if $H$ is not Hermitian, it only means that any such inner product cannot be the standard Dirac one. To find an inner product that is time independent, we introduce a time-independent  operator $V$ and evaluate
\begin{eqnarray}
i\frac{\partial}{\partial t}\langle \psi(t)\vert V\vert \psi(t)\rangle=\langle \psi(t)\vert (VH-H^{\dagger}V)\vert \psi(t)\rangle.
\label{5.3}
\end{eqnarray}
Thus $\langle \psi(t)\vert V\vert \psi(t)\rangle$ will be time independent
 if there exists a $V$ that obeys 
\begin{eqnarray}
VH=H^{\dagger}V,\quad VHV^{-1}=H^{\dagger},
\label{5.4}
\end{eqnarray}
with the second condition requiring that $V$ be invertible, something we take to be the case here.
 The $VHV^{-1}=H^{\dagger}$ condition is  known as pseudo-Hermiticity and was introduced into $PT$ theory in \cite{Mostafazadeh2002}, and with $V^{-1}e^{iH^{\dagger}t}V=e^{iHt}$, the $V^{-1}U^{\dagger}(t)VU(t)=I$ condition is known as pseudounitarity. In \cite{Mannheim2018a} it was shown that this  pseudo-Hermiticity condition is both necessary and sufficient for the time independence of inner products if the eigenspectrum of $H$ is complete. Pseudounitarity thus generalizes ordinary $U^{\dagger}(t)U(t)=I$ unitarity to the non-Hermitian case (while including it if $V=I$), while the use of complex Lorentz invariance enables us to generalize the $CPT$ theorem to the non-Hermitian case as well \cite{Mannheim2018a}.

The $VHV^{-1}=H^{\dagger}$ condition entails that the relation between $H$ and $H^{\dagger}$ is isospectral. Thus every eigenvalue of $H$ is an eigenvalue of $H^{\dagger}$. Consequently the eigenvalues of $H$ are  either real or in complex conjugate pairs. But this is the antilinear symmetry condition. Thus for any $H$ whose eigenspectrum is complete there always will be a $V$ operator if $H$ has an antilinear symmetry, with $\langle \psi(t)\vert V\vert \psi(t)\rangle$ being the most general inner product that one could introduce that is probability conserving. If we introduce right eigenvectors $\vert R\rangle$ of $H$ according to  $H\vert R\rangle=E\vert R \rangle$, we have
\begin{eqnarray}
\langle R\vert H^{\dagger}=E^*\langle R\vert=\langle R\vert VHV^{-1},\qquad \langle R\vert VH=E^*\langle R\vert V.
\label{5.5b}
\end{eqnarray}
Consequently, we  can identify a left eigenvector $\langle L\vert=\langle R\vert V$, and can write the inner product as $\langle R\vert V\vert R\rangle=\langle L\vert R\rangle$.

Thus in general we can  identify the left-right inner product $\langle L\vert R\rangle$ as the most general probability-conserving inner product in the antilinear case, a form that could perhaps be  anticipated since a Hamiltonian cannot have any more eigenvectors than its left and right ones.

Thus the way to generalize Hermitian quantum mechanics is to replace the dual space that is built out of the Hermitian conjugate bras $\langle R\vert$ of a given set of $\vert R\rangle$ kets by a dual space built on  $\langle R\vert V=\langle L\vert$ bras instead, since the Schr\"odinger equation $H\vert \psi\rangle=E\vert \psi\rangle$  only specifies the ket.

Moreover, while this antilinear requirement recovers standard probability-conserving Hermitian quantum mechanics when $V=I$, for $V\neq I$ it is not just a more general probability-conserving requirement, it is actually the most general, and thus has to be used when  the Hamiltonian is not Hermitian.

Returning now to the quantum-mechanical harmonic oscillator and the square well. We see that these hundred-year-old quantum-mechanical systems  are not in fact Hermitian theories but instead are $PT$ theories. Actually they are some  of the first ever $PT$ theories, though it took one hundred years to realize it.

\medskip
\section{STOKES WEDGES AND $PT$ SYMMETRY}
\label{S4}
\medskip

The existence of non-normalizable wave functions and a procedure for dealing with them is a further feature of the $PT$ symmetry program of  Bender and collaborators. With wave functions not being normalizable, one cannot throw surface terms away in an integration by parts with $\langle \psi_1\vert H\vert\psi_2\rangle]^*\neq \langle \psi_2\vert H\vert\psi_1\rangle$, with the Hamiltonian not being self-adjoint in this basis. For $p_x=-i\partial_x$ for instance we have $[-i\int dx \psi_1^*\partial_x\psi_2]^*=i\int dx \psi_1\partial_x\psi_2^*=-i\int dx \psi_2^*\partial_x\psi_1+i(\psi^*_2\psi_1)|^{\infty}_{-\infty}$).  
\vskip-0.2cm
\begin{figure}[H]
\centering
\includegraphics[scale=0.67]{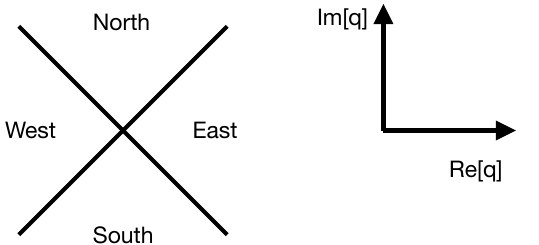}
\caption{The various complex $q$ plane Stokes wedges for the simple harmonic oscillator.}
\label{Xgraph}
\end{figure}
\vskip-0.25cm

For a Hamiltonian that is not self-adjoint in a given coordinate domain the techniques of $PT$ theory enable one to find a different domain in which the Hamiltonian is self-adjoint (see e.g. 
\cite{Bender2007}). Thus the $\bar{\psi}_0(q)=e^{-q^2m\omega/2\hbar}f(q)$ function with asymptotic limit $e^{-q^2m\omega/2\hbar}f(q)\rightarrow (\hbar/2qm\omega)e^{q^2m\omega/2\hbar}$ will converge if we replace $q$ by $\pm iq$, or more generally continue  $q$ into the so-called Stokes wedge given by the north and south quadrants of a letter X drawn in the complex $q$ plane (see Fig. \ref{Xgraph}).

For operators we make the similarity transformation 
$e^{\pi\hat{p}\hat{q}/2}\hat{q}e^{-\pi\hat{p}\hat{q}/2}=-i\hat{q}:=-i\hat{r}$, $e^{\pi\hat{p}\hat{q}/2}\hat{p}e^{-\pi\hat{p}\hat{q}/2}=i\hat{p}:=i\hat{s}$. Under this transformation we find that
\begin{eqnarray}
e^{\pi\hat{p}\hat{q}/2}\hat{H}e^{-\pi\hat{p}\hat{q}/2}&=&\tilde{H}=-\frac{\hat{s}^2}{2m}-\frac{m\omega^2\hat{r}^2}{2}, \qquad [\hat{r},\hat{s}]=i\hbar,
\nonumber\\
\qquad 
i\hbar \frac{\partial \psi(r,t)}{\partial t}&=&-\left[ -\frac{\hbar^2}{2m}\left(\frac{\partial}{\partial r}\right)^2+\frac{m\omega^2 r^2}{2}\right]\psi(r,t).
\label{3.5}
\end{eqnarray}
Thus if $[q,-i\hbar \partial/\partial q]= i\hbar$, then $[-iq,-i\hbar \partial/\partial(-iq)]= i\hbar$, so that $[r,-i\hbar \partial/\partial r]= i\hbar$.

Despite the overall minus sign on the right-hand side of  (\ref{3.5}), wave functions such as $\hat{\psi}_0(r,t)=e^{-iE_0t}e^{r^2m\omega/2\hbar}\hat{f}(r)$ (where $\hat{f}(r)$ is given in (\ref{3.6})) with well-behaved asymptotic limit  $e^{-iE_0t}(\hbar/2mr\omega)e^{-r^2m\omega/2\hbar}(1-1/2r^2+\ldots)$  are eigenstates of $\tilde{H}$ and still have positive eigenvalues (as can readily be checked and as must be the case since one cannot change eigenvalues under a similarity transformation). 

For the general linearly in time, non-energy-eigenstate $\hat{\psi}(r,t)=e^{-iE_0t}e^{r^2m\omega/2\hbar}[\hat{f}(r)t+i\hat{g}(r)]$, and with  the prime denoting the derivative with respect to $r$, we obtain
\begin{eqnarray}
&&\frac{\hbar^2}{2m}\left[\hat{f}^{\prime\prime}+\frac{2rm\omega}{\hbar}\hat{f}^{\prime}\right]=0, \quad \frac{\hbar^2}{2m}\left[\hat{g}^{\prime\prime}+\frac{2rm\omega}{\hbar}\hat{g}^{\prime}\right]=\hbar \hat{f}(r),
\nonumber\\
&&\hat{f}(r)=\left(\frac{\hbar}{m\omega}\right)^{1/2}\left[-\theta(r)\int_{r(m\omega/\hbar)^{1/2}}^{\infty}dye^{-y^2}
+\theta(-r)\int_{-r(m\omega/\hbar)^{1/2}}^{\infty}dye^{-y^2}\right],
\nonumber\\
&&\hat{g}^{\prime}(r)=\frac{2m}{\hbar}e^{-r^2m\omega/\hbar}\int_0^rdy e^{y^2m\omega/\hbar}\hat{f}(y),\quad \hat{g}(r)=\frac{2m}{\hbar}\int_0^rdye^{-y^2m\omega/\hbar}\int_0^ydz e^{z^2m\omega/\hbar}\hat{f}(z),
\nonumber\\
\label{3.6}
\end{eqnarray}
with the needed convergent $r\rightarrow \infty$ asymptotic behavior 
$$\hat{f}(r)\rightarrow -\hbar e^{-r^2m\omega/\hbar}/2rm\omega, \quad \hat{g}(r)\rightarrow \hbar e^{-r^2m\omega/\hbar}{\rm ln}r^2/4m\omega^2r.$$
 We thus see that the commutation algebra has two inequivalent representations, the standard one in  the east, west quadrants of the letter X in the complex $q$ plane, quadrants that contain the real $q$ axis;  and the $PT$ one in its north and south quadrants, quadrants that contain the imaginary $q$ axis. Both realizations are valid and the energy eigenvalues are real and positive in both. A similar analysis holds for the negative energy modes, with the standard $\Psi(q)$ being normalizable in the north and south quadrants and the non-standard $\overline{\Psi}(q)$ being normalizable in the east and west quadrants.
 
 Having now established the relevant $PT$ domain, we now show how to use the techniques of $PT$ theory to establish probability conservation for modes  that grow linearly in time.

\medskip
\section{THE LINEAR IN TIME SECTOR}
\label{S5}
\medskip
For each north-south Stokes wedge eigenvalue there is a generic $f(r)$ type mode and an accompanying generic $f(r)t+ig(r)$ type mode. However, only one of them is an eigenstate of the Hamiltonian. The eigenstates of the Hamiltonian thus do not span the full space of solutions to the theory and the Hamiltonian cannot be diagonalized. Such situations are known as Jordan-block situations, with Jordan having shown that any finite-dimensional matrix can either be diagonalized by a similarity transformation or brought to the non-diagonalizable Jordan canonical form in which all non-zero elements are equal to each other, with the non-zero ones filling out all of the the main diagonal (or a common multiplier thereof) and all of one of its next to leading diagonals. The energies at which this occurs are known as exceptional points. Since there are two modes for a given $f(r)$ and $f(r)t+ig(r)$ pair, we can treat them as vectors in a two-dimensional space with Jordan-block matrix
\begin{eqnarray}
M=\pmatrix
{1&1\cr
0&1}
=\pmatrix{
1&0\cr 
0&1}+\pmatrix{
0&1\cr
0&0}=\sigma_0+\frac{1}{2}(\sigma_1+i\sigma_2)=\sigma_0+\sigma_+.
\label{4.1}
\end{eqnarray}
It has two eigenvalues, both equal to one (the trace is $2=1+1$ and the determinant is  $1=1 \times 1$), but only one left-eigenvector and only one right-eigenvector with a zero norm overlap, viz.
\begin{eqnarray}
&&\pmatrix{
1&1\cr
0&1}
\pmatrix{
a\cr 
b}=\pmatrix{
a+b\cr
b}=\pmatrix{
a\cr
b}, 
\quad \pmatrix{
b&a}\pmatrix{
1&1\cr
0&1}=\pmatrix{
b&b+a}=\pmatrix{
b&a}, 
\nonumber\\
&&
a=1,~~b=0,
\quad \pmatrix{
0&1}
\pmatrix{
1\cr
0}=0.
\label{4.2}
\end{eqnarray}
With $M=\sigma_0+\sigma_+$, $[\sigma_0,\sigma_+]=0$, and $\sigma_+^2=0$, the time evolution associated with $M$ is given by
\begin{eqnarray}
e^{-iMt}=e^{-i\sigma_0t}e^{-i\sigma_+t}=e^{-i\sigma_0t}[1-i\sigma_+t],\qquad e^{-iMt}
\pmatrix{
a\cr
b}=e^{-i\sigma_0 t}\pmatrix{
a-itb\cr 
b},
\label{4.3}
\end{eqnarray}
to thus naturally lead to the linear  time evolution behavior that we want.

For a generic $ft+ig$ type mode (one for the oscillator or square well for instance) we can construct explicit right-vector and left-vector solutions to the Schr\"odinger equation associated with $M$, viz. 
\begin{eqnarray}
i\frac{\partial}{\partial t}\pmatrix{
e^{-it}(g-itf)\cr
e^{-it}f}=\pmatrix{e^{-it}(g-itf+f)\cr
e^{-it}f}
=\pmatrix{
1&1\cr 
0&1}
\pmatrix{
e^{-it}(g-itf)\cr
e^{-it}f},
\label{4.4}
\end{eqnarray}
and
\begin{eqnarray}
 -i\frac{\partial}{\partial t}\pmatrix{
e^{it}f^*,&
e^{it}(g^*+itf^*)}&=&\pmatrix{
e^{it}f^*,e^{it}(g^*+itf^*+f^*)}
\nonumber\\
&=&\pmatrix{e^{it}f^*,e^{it}(g^*+itf^*)}
\pmatrix{
1&1\cr 
0&1}.
\label{4.5}
\end{eqnarray}
These modes satisfy the Schr\"odinger equation but are not energy eigenstates.
The various  overlaps for the theory (including the $ e^{-it}$ eigenstate with $a=1$, $b=0$) are given by
\begin{eqnarray}
\pmatrix{e^{it}f^*,e^{it}(g^*+itf^*)\cr
}\pmatrix{
e^{-it}(g-itf)\cr
e^{-it}f
}=f^*g+g^*f,\qquad \pmatrix{
0,e^{it} 
} \pmatrix{
e^{-it}\cr
0}=0,
\nonumber\\
 \pmatrix{e^{it}f^*,e^{it}(g^*+itf^*)}\pmatrix{
e^{-it}\cr 
0
} =f^*,\quad \pmatrix{0,e^{it}}\pmatrix{
e^{-it}(g-itf)\cr 
e^{-it}f
}=f.
\label{4.7}
\end{eqnarray}
These various overlaps are all time independent, as they must be since there does exist  a $V$ that effects $VMV^{-1}= M^{\dagger}$, viz. $V=\sigma_1$. Since $\hat{f}(r)$ and $\hat{g}(r)$ are bounded at large $r$ in the harmonic oscillator case (though not in the square well case where there are no Stokes wedges in which wave functions are bounded), the subsequent integrations over $r$ are all finite. Thus in the north-south Stokes wedge in the complex $q$ plane we can construct an oscillator inner product in which $\langle L\vert=\langle R\vert \sigma_1$, with all $\langle L\vert R\rangle$ matrix elements being time independent, finite, and non-negative. The discussion repeats identically for the higher energy eigenvalues, with each pair of $\hat{f}(r)$ type and $\hat{f}(r)t+\hat{g}(r)$ type modes forming its own two-dimensional Jordan-block matrix, and with all of these two-dimensional matrices being combined into one big block diagonal matrix. In this Stokes wedge we thus recognize each energy eigenvalue as being at what is known as an exceptional point.

\medskip

\section{APPLICATION OF $PT$ SYMMETRY TO  DECAY AND EXCITATION}
\label{S6}
\medskip

To illustrate how $PT$ symmetry works when there are complex energy eigenvalues we consider a typical  non-Hermitian $2\times 2$ matrix (a simple analog of a two-energy-level atomic system)

\begin{eqnarray}
M(s)=\pmatrix{
1+i&s\cr
s&1-i
},
\label{6.1}
\end{eqnarray}
where the parameter $s$ is real and positive. The matrix $M(s)$ does not obey the Hermiticity condition $M_{ij}=M^*_{ji}$. However, if we set $P=\sigma_1$ and  $T=K$, where $K$ denotes complex conjugation we obtain $PTM(s)[PT]^{-1}=M(s)$, with $M(s)$ thus being  $PT$ symmetric for any value of  the real parameter $s$. With the eigenvalues of $M(s)$ being given by $E_{\pm}=1 \pm (s^2-1)^{1/2}$, we see that both of these eigenvalues are real if $s$ is either greater or equal to one, and form a complex conjugate pair if $s$ is less than one, just as is to be expected with $PT$ symmetry. If $s=1$ we lose an eigenstate (the two complex conjugate eigenfunctions become equal) and $M(s)$ then becomes a non-diagonalizable Jordan-block matrix.

\bigskip
For the complex conjugate eigenvalue case with $s<1$ we can diagonalize $M(s)$ via $S=\cosh\alpha+\sigma_2 \sinh\alpha$ with $\tanh(2\alpha)=s$, so as to give
\begin{eqnarray}
M^{\prime}(s<1)&=&SM(s<1)S^{-1}\nonumber\\
&=&\pmatrix{1+i(1-s^2)^{1/2}&0\cr 0&1-i(1-s^2)^{1/2}}
=\pmatrix{E_0+i\Gamma &0\cr 0&E_0-i\Gamma}.
\label{6.9}
\end{eqnarray}
The diagonal $M^{\prime}(s<1)$ given in (\ref{6.9}) is $PT$ symmetric under $P=\sigma_1$, $T=K$. There will thus be a relevant $V$, and it is given by $V=i\sigma_2$. With this $V$,  and with $E_0=1$, the eigenkets, eigenbras, and the  orthogonality and closure relations are given by 
\begin{eqnarray}
u_+&=&e^{-it+\Gamma t}\pmatrix{1\cr 0},~u_-=e^{-it-\Gamma t}\pmatrix{0\cr 1},~ u_+^{\dagger}V=e^{it+\Gamma t}\pmatrix{0&1},~u^{\dagger}_-V=e^{it-\Gamma t}\pmatrix{-1 &0},
\nonumber\\
u_{\pm}^{\dagger}Vu_{\pm}&=&0,~~ u_{-}^{\dagger}Vu_{+}=- 1,~~ u_{+}^{\dagger}Vu_{-}=+ 1,
~~u_-u_+^{\dagger}V-u_{+}u_{-}^{\dagger}V=I.
\label{6.3}
\end{eqnarray}
The appearance of the $-1$ factor in $u_{-}^{\dagger}Vu_{+}$ is not indicative of any possible negative norm ghost problem since  $u_{-}^{\dagger}Vu_{+}$ is a transition matrix element between two different states, and not the overlap of a state with its own conjugate.

As we see, all of the $V$-based inner products are time independent, with the only non-vanishing ones being the ones that link the decaying and growing modes. As the population of one level decreases the population of the other level increases by the same amount, with probability conservation requiring that we consider both levels together and not just one (the decaying one) as is usually done in the  standard Breit-Wigner approach. 

\medskip
\subsection{The relevant  propagator}
\medskip

Given $u_{\pm}^{\dagger}Vu_{\pm}=0$,  $u_{+}^{\dagger}Vu_{-}=+ 1$,  $ u_{-}^{\dagger}Vu_{+}=- 1$, the associated propagator is  given by
\begin{eqnarray}
D_{PT}(E)=\frac{u_{+}^{\dagger}Vu_{-}}{E-(E_0-i\Gamma)}+\frac{u_{-}^{\dagger}Vu_{+}}{E-(E_0+i\Gamma)}=\frac{1}{E-(E_0-i\Gamma)}-\frac{1}{E-(E_0+i\Gamma)}.
\label{6.4}
\end{eqnarray}
Thus we obtain
\begin{eqnarray}
D_{PT}(E)=-\frac{2i\Gamma}{(E-E_0)^2+\Gamma^2},
\label{6.5}
\end{eqnarray}
to thus give the same negative imaginary sign for the propagator as obtained in the standard Breit-Wigner 
$$D_{\rm BW}(E)=\frac{1}{E-E_0+i\Gamma}
=\frac{E-E_0-i\Gamma}{(E-E_0)^2+\Gamma^2}$$
that only contained one pole, so that operationally  $D_{\rm BW}(E)$ and $D_{PT}(E)$  are equivalent. Thus even with two poles in the $PT$ case, there is only one observable resonance and not two.

\medskip
\subsection{Negative time delay}
\medskip

While $D_{PT}(E)$ gives the energy dependence of the propagator,  how we determine its time dependence, viz. 
\begin{eqnarray}
D_{PT}(t)&=&\frac{1}{2\pi }\int^{\infty}_{-\infty} dEe^{-iEt}D_{PT}(E)
\nonumber\\\
&=&\frac{1}{2\pi }\int^{\infty}_{-\infty} dEe^{-iEt}\left[\frac{1}{E-(E_0-i\Gamma)}-\frac{1}{E-(E_0+i\Gamma)}\right]
\label{6.6}
\end{eqnarray}
depends on the form of the  contour that we choose in the complex $E$ plane. There are two poles in $D_{PT}(E)$, one above the real $E$ axis and one  below, and we can suppress the lower-half circle contribution when $t>0$, and suppress the upper-half circle contribution when $t<0$. However, in order to  be able to combine the two propagators  so as to give the net propagator given in (\ref{6.5}),  we need the two poles in $D_{PT}(E)$ to be in the same contour. We thus deform the contour around the upper-half plane pole at $E=E_0+i\Gamma$ so that it contributes when we close below. And with both poles then being in the same contour, we obtain
\begin{eqnarray}
D_{PT}(t)=-i\theta(t)[e^{-iE_0t-\Gamma t}-e^{-iE_0t+\Gamma t}].
\label{6.7}
\end{eqnarray}
Thus we obtain both a forward in time growing mode and a forward in time decaying mode. Thus we obtain a time-advanced, negative-width generalization of the positive-width time delay produced by a potential well. Negative time delay is thus causal, and does not go backward in time.

In the standard Breit-Wigner approach to resonances there is a time delay due to the wave being held by the well for a finite time. We can associate this time delay with an energy-dependent phase shift of the form $\tan \delta=\Gamma/(E_0-E)$, a phase shift equal to $\pi/2$ at resonance, together with a scattering amplitude and time delay of  the form  \cite{Wigner1955}
\begin{eqnarray}
f_-(E)=e^{i\delta}\sin\delta= \frac{\Gamma}{E_0-i\Gamma-E},~~ \Delta T(E)=\hbar\frac{d\delta}{dE}=\frac{\hbar\Gamma}{[(E-E_0)^2+\Gamma^2]},~~ \Delta T(E_0)=\frac{\hbar}{\Gamma}.~
\label{6.8a}
\end{eqnarray}

Similarly, we can associate the time advance  with an energy-dependent phase shift of the form $\tan \delta=-\Gamma/(E_0-E)$, a phase shift equal to $-\pi/2$ at resonance, together with a scattering amplitude and time advance of  the form  \cite{Mannheim2025}
\begin{eqnarray}
f_+(E)=- \frac{\Gamma}{E_0+i\Gamma-E},~\Delta T(E)=\hbar\frac{d\delta}{dE}=-\frac{\hbar\Gamma}{[(E-E_0)^2+\Gamma^2]},~ \Delta T(E_0)=-\frac{\hbar}{\Gamma}.~
\label{6.8}
\end{eqnarray}
This time advance is caused by the wave being propelled forward  by the well for a finite time.
Thus in $PT$-symmetric quantum mechanics  a time advance (viz. a negative time delay) is natural.

Rather than work with matrices we can also write a wave equation with solutions $e^{-iE_0t+\Gamma t}$ and $e^{-iE_0t-\Gamma t}$ with opposite signs for $\Gamma$. Specifically, setting $E=id/dt$ in $(E-E_0-i\Gamma)(E-E_0+i\Gamma)=0$ we obtain
\begin{eqnarray}
\left[\frac{d^2}{dt^2}+2iE_0\frac{d}{dt}-E_0^2-\Gamma^2\right]\psi(t)=0.
\label{6.12}
\end{eqnarray}

In contrast, for  a damped harmonic oscillator with energy $E=E_0-i\Gamma$ and  wave function $e^{-iE_0t-\Gamma t}$ we have
\begin{eqnarray}
\left[\frac{d^2}{dt^2}+2\Gamma\frac{d}{dt}+E_0^2+\Gamma^2\right]\psi(t)=0.
\label{6.13}
\end{eqnarray}
Since (\ref{6.13}) is a second-order differential equation it has a second solution with energy eigenvalue $-E_0-i\Gamma$ and wave function  $e^{iE_0t-\Gamma t}$ with the opposite sign for $E_0$, a solution that is also damped rather than growing as the imaginary part of the energy of the second solution is also $-i\Gamma$. In energy space (\ref{6.13}) is written as $(E-E_0+i\Gamma)(E+E_0+i\Gamma)=0$.  However, the $PT$ symmetry wave equation associated with (\ref{6.12}) provides for both time delay and time advance rather than just the standard Breit-Wigner type time delay. 

\medskip
\section{APPLICATION OF $PT$ SYMMETRY TO HADRONIC AND ATOMIC EXCITATION AND DECAY}
\label{S7}
\medskip

In order to apply these pseudo-Hermitian $PT$ ideas we need two energy eigenvalues $E_0+i\Gamma$ and $E_0-i\Gamma$, just   as in (\ref{6.9}). In processes such as radioactive decay it initially appears that we only have decay, viz. $e^{-i(E_0-i\Gamma)t}=e^{-iE_0t-\Gamma t}$. However, when a system decays it produces decay products (e.g. $n\rightarrow p+e+\bar{\nu}_e$), and as the population of the decaying states decreases the  population of the decay products increases. And not only that, it grows  by an equal and opposite amount, with the total probability thus being conserved. Hence, when we take the decay products into consideration the decay products are described by $e^{-i(E_0+i\Gamma)t}=e^{-iE_0t+\Gamma t}$, with the overlap $e^{+iE_0t+\Gamma t}e^{-iE_0t-\Gamma t}$ being time independent, just as required in (\ref{6.3}). While the  $n\rightarrow p+e+\bar{\nu}_e$ decay proceeds via the weak interaction we can consider the unstable $n$ as an in-state prior to the decay and the free $ p+e+\bar{\nu}_e$ as an out-state subsequent to the decay, i.e., both configurations can be described by the free $H_0$ eigenstates given in (\ref{1.1a}) above.

A second example is resonant  hadron scattering, as this also falls into the (\ref{1.1a}) case. A typical example is $\pi^-+p\rightarrow \Delta^0(1232)\rightarrow \pi^0+n$. This is a two stage process in which an unstable $\Delta^0$ is produced by $\pi^++p$ scattering (viz. $E_0-i\Gamma$), and then decays into $\pi^0+n$ ($E_0+i\Gamma$). We can consider the first stage as being  $\pi^++p$ as the  in-state and $\Delta^0(1232)$ as the out-state with a short range Hamiltonian (such as the  square well)  acting in between to produce the unstable $\Delta^0(1232)$ state. And we can consider the second stage with $\Delta^0(1232)$ as the in-state and  $\pi^0+n$ as the out-state, with a short range interaction in between that produces the decay products. The $\Delta^0(1232)$ wave function is the outgoing Gamow vector $\psi_{outg}(r>a,t)=C(e^{ik_Rr- k_Ir}/r)e^{-iE_0t- \Gamma t}$ given in (\ref{3.17e}), a function that is an eigenstate of both the square well Hamiltonian and a free Hamiltonian $H_0$. With the outgoing $\pi^0+n$ wave function being associated with $E_0+i\Gamma$, its radial dependence must be of the form  $e^{i(k_R+ik_I)r}=e^{ik_Rr-k_Ir}$ where now $k_I$ is positive (since $E_I$ is positive). I.e.,  the wave function is given by  the outgoing anti-Gamow vector counterpart $\psi_{AG}(r>a,t)=C(e^{ik_Rr-k_Ir}/r)e^{-iE_0t+ \Gamma t}$, a function that is an eigenstate of the free $H_0$, but not that of the square well (it does not satisfy the square well boundary condition (\ref{5.1}) at $r=a$), with the square well playing no role in the second stage. For these wave functions the relevant overlap is $\psi^*_{AG}(r>a,t)\psi_{outg}(r>a,t)=C^*C/r^2$, and this is just the normalization of a continuum spherical wave with real energy and momentum, and is thus just as acceptable.

With there being two poles in the full scattering amplitude for $\pi^-+p\rightarrow \pi^0+n$ (one for each stage), we combine (\ref{6.8a}) and (\ref{6.8}) and obtain the total scattering amplitude and cross section
\begin{eqnarray}
f_{\rm tot}(E)=f_-(E)+f_+(E)=\frac{\Gamma}{E_0-i\Gamma-E}-\frac{\Gamma}{E_0+i\Gamma-E}, ~~\vert f_{\rm tot}(E)\vert^2=\frac{4\Gamma^4}{[(E_0-E)^2+\Gamma^2]^2}.
\label{7.1}
\end{eqnarray}
\begin{figure}[H]
\centering
\includegraphics[scale=0.41]{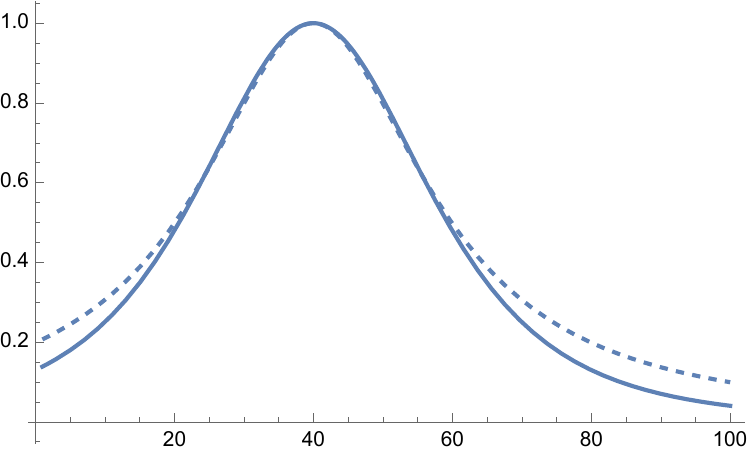}
\caption{Two pole $\vert f_{\rm tot}(E)\vert^2$ (solid curve) with $E_0=40$, $\Gamma=30$ and single Breit-Wigner-shaped  pole $\vert f_{-}(E)\vert^2$ (dashed curve) with $E_0=40$, $\Gamma_{\rm BW}=19.9.$}
\label{fit}
\end{figure}
Despite the presence of two poles there is  just one observable resonance in the cross section, not two. To illustrate this in Fig. \ref{fit}  we plot  $\vert f_{\rm tot}(E)\vert^2$ as a function of energy in a typical case in which $E_0=40$, $\Gamma=30$. We have normalized $\vert f_{\rm tot}(E)\vert^2$ to $\vert f_{\rm tot}(E)\vert^2=1$, as could be achieved by replacing  $V=i\sigma_2$ by $V=i\sigma_2/2$ in (\ref{6.3}) since this would leave $M_2^{\dagger}=VM_2V^{-1}$ unchanged. To compare with  the single pole $\vert f_{-}(E)\vert^2$ we also plot the Breit-Wigner-shaped $\vert f_{\rm -}(E)\vert^2$  with the same $E_0$ and vary its $\Gamma$ which we label $\Gamma_{\rm BW}$, and  get agreement with  $\vert f_{\rm tot}(E)\vert^2$ when $\Gamma_{\rm BW}$ equals $19.9$.  As we see from the figure $\vert f_{\rm tot}(E)\vert^2$ and $\vert f_{-}(E)\vert^2$ agree remarkably well. Thus we now recognize that what were thought to be Breit-Wigner $\vert f_{-}(E)\vert^2$ type fits are instead complex two pole  $\vert f_{\rm tot}(E)\vert^2$ fits. This would not affect an extracted value for the position of a resonance peak at $E_0$, but would require a reevaluation of a fitted resonance width since $\Gamma_{\rm BW}$ is not equal to the fitted  $\Gamma$. 

As another example  we note that in the standard discussion of atomic spontaneous emission consideration is only given to the decay of the excited state with energy $E_0-i\Gamma$. However, the electron-photon interaction that causes the decay is $PT$ symmetric (actually $CPT$ symmetric but the energies involved are too low to create electron-positron pairs, and multiphoton emission is negligible). Thus there must also be an energy $E_0+i\Gamma$ involved in the process. This energy is associated with the excitation of the ground state into the first excited due to the absorption of an incoming photon. I.e., it is due to the absorption of the incoming photon into the virtual photon cloud that accompanies the ground state electron, the same virtual photon cloud from which the spontaneous photon emission from the  excited atomic state then occurs. However, to get any line width at all we need a complete set of non-square-integrable plane waves. Unlike the complete on-shell out-state $\pi^0+n$ plane wave modes discussed above, for the atomic case  these modes are contained within the off-shell virtual atomic photon cloud, to thus give a quite novel and surprising outcome.

 With $PT$ symmetry the associated time delay and time advance will cancel each other identically \cite{Mannheim2025}. In a typical atomic case $E_0$ is order 1 eV and $\hbar/E_0$ is order $10^{-15}$ seconds,  while $\Gamma$ is of order $10^{-6}$ eV, and $\hbar/\Gamma$ is of order $10^{-9}$ seconds. Thus to within  $ 10^{-15}$ seconds the emission of the photon by the upper level  essentially occurs at the same  instant as the initial absorption of a photon by the lower level with no $10^{-9}$  seconds time delay. In the experiments of \cite{Sinclair2022} and \cite{Angulo2024}, which use ultracold rubidium atoms, an effect of this type  has been reported, with  the authors of \cite{Sinclair2022} noting that photons are scattered long before the atom’s spontaneous lifetime has elapsed, while the authors of   \cite{Angulo2024}  report detecting a negative time delay. We thus identify an apparently previously unrecognized role for $PT$ symmetry in atomic transitions.

\medskip

\section{CONCLUSIONS}
\label{S8}
\medskip
To conclude, we note that  with the simple harmonic oscillator and the square well having been studied since the very beginning of quantum mechanics, it is quite surprising not only to find new sets of harmonic oscillator and square well solutions, but to find that some of them are of a Jordan-block or complex conjugate energy eigenvalue  $PT$ theory form rather than of a Hermitian theory form, with the simple harmonic oscillator not being quite so simple and the square well not being quite so square as they had been thought to be. Our study here provides an explicit realization of  our general contention \cite{Mannheim2018a} that antilinearity is more basic to quantum theory than Hermiticity.

\end{document}